\documentclass[twocolumn,twocolappendix,linenumber]{aastex7} 
\usepackage[utf8]{inputenc}
\usepackage{enumerate}
\usepackage{graphicx}
\usepackage{mathtools}
\usepackage{comment}
\usepackage{tabularx}
\usepackage{amsmath}
\usepackage{changepage}
\usepackage{amssymb}
\usepackage{lipsum} 
\usepackage{float}
\usepackage{commath}
\usepackage{enumerate}
\usepackage{longtable}
\usepackage{stackengine}
\usepackage{xcolor}
\usepackage{cleveref}
\usepackage[caption=false]{subfig}
\usepackage{placeins}
\usepackage[ruled,lined]{algorithm2e}

\AfterEndEnvironment{figure}{\noindent\ignorespaces}
\newcommand{\gaia}{\textit{Gaia}}
\newcommand{\kms}{\ensuremath{\mathrm{km\,s^{-1}}}}
\newcommand{\kpckms}{\ensuremath{\mathrm{kpc\,km\,s^{-1}}}}
\newcommand{\feh}{\ensuremath{\mathrm{[Fe/H]}}}

\begin{document}
\title{Phase-Space Shells from the Milky Way's Last Major Merger}

\author[0000-0001-8042-5794]{Jacob Nibauer}
\affiliation{Center for Astrophysics $\mid$ Harvard \& Smithsonian, 60 Garden St, Cambridge, MA 02138, USA}
\affiliation{The NSF AI Institute for Artificial Intelligence and Fundamental Interactions, MIT, Cambridge, MA 02139, USA}
\email{jnibauer@cfa.harvard.edu}

\author[0000-0002-0572-8012]{Vedant Chandra}
\altaffiliation{NASA Hubble Fellow}
\affiliation{MIT Kavli Institute for Astrophysics and Space Research, 70 Vassar St, Cambridge, MA 02139, USA}
\email{chandra@mit.edu}

\correspondingauthor{Jacob~Nibauer}
\email{jnibauer@cfa.harvard.edu}

\begin{abstract}
\noindent
The majority of the Milky Way's stellar halo is thought to have been accreted from a single major merger $\approx 10$~Gyr ago, the `Gaia-Sausage-Enceladus' (GSE). 
Major radial mergers like GSE are expected to deposit kinematically coherent shells in the outer halo, formed by stripped stars piling up at their orbital apocenters. 
We use spectrophotometry from \textit{Gaia} DR4 to assemble an all-sky sample of luminous red-giant stars with radial velocities out to $50$~kpc.
These outer halo stars reveal two nested shell-like structures that preferentially appear at GSE metallicities. We fit a forward model for the apocenter distribution of halo stars, and find that the shells are centered at apocenters of $13$ and $23~\rm{kpc}$. The shells are consistent with fully phase-mixed debris, and the data disfavor material stripped within the last $\sim 3~\rm{Gyr}$. We find that a rotating Galactic bar does not reproduce these features. The shells coincide with known breaks in the density profile of the halo, and provide a new probe of the GSE merger and the Galactic potential out to 30~kpc.
\vspace{1cm}
\end{abstract}

\section{Introduction}
The majority of the stellar halo of the Milky Way is built from the accreted debris of a single major merger, the Gaia-Sausage-Enceladus (GSE; \citealt{Deason2013, Belokurov2018, Helmi2018}). GSE stars lie on highly radial, eccentric orbits with a metallicity distribution peaking around \feh$\approx -1.2$ \citep{Feuillet2020, Naidu2020} and dominate the stellar halo within $\sim 30~\rm{kpc}$ \citep{Naidu2020, Naidu2021}. Star formation histories and stellar ages place the accretion of the GSE around 8-10~\rm{Gyr} ago \citep{Gallart2019, Bonaca2020,Montalban2021,Woody2025}. The GSE event is thought to be the last major merger of our Galaxy \citep{Deason2024}.

Because the debris is on such radial orbits, the GSE's spatial distribution is not expected to be smooth. Stars on eccentric orbits spend most of their time near apocenter, so debris released with similar energies tends to pile up at a common radius. This pile-up gives rise to stellar shells or caustics, which are observed out to large distances in external galaxies (e.g., \citealt{1983ApJ...274..534M,2020A&A...634A..73E, 2022A&A...660A..28B}). In the Milky Way, reconstructing a stellar shell from inside out is challenging, though there have been hints of shell like structures resulting from the GSE in the radial stellar number density. \citet{Deason2013, Deason2018} finds a density break in the stellar halo at $r \sim 20~\rm{kpc}$, and the Hercules-Aquila Cloud and Virgo overdensity are thought to be of a similar origin \citep{2019ApJ...886...76D,2019MNRAS.482..921S, Naidu2021}. Simulations of the GSE merger predict apocenters near $15$ and $30~\rm{kpc}$ \citep{Naidu2021}, and constraints from the H3 survey found evidence for a double break in the density profile of the stellar halo found at flattened radii of $12$ and $28~\rm{kpc}$ \citep{Han2022}. Even more distant overdensities at 60-90~\rm{kpc} have been interpreted as the outermost apocenters of the GSE debris, which retain a spatially coherent memory of the merger \citep{Chandra2023, Zinnovo}.

A break in the density profile is only a projection of the phase-space structure of the merger debris. Liouville's theorem requires that phase-space density is conserved, so as the debris spreads in radius and azimuth, it must narrow in velocity (see, e.g., \citealt{1999MNRAS.307..877T, 1999MNRAS.307..495H}). The debris of a radial merger is organized into shells, which have long been produced in simulations (see, e.g., \citealt{Quinn1984, 1986A&A...166...53D,1988ApJ...331..682H, 1992ApJ...399L.117H, 2015MNRAS.454.2472H}). In the plane of galactocentric radius and radial velocity, $(r,v_r)$, each shell is a loop that turns around at its apocenter where $v_r \approx 0$. Early on in the deposition of the debris, the loop can turn around at $v_r>0$ due to steep energy gradients in the shell. A turnaround at $v_r>0$ has been proposed as a measure of the stripping time of the debris and of the potential \citep{SandersonHelmi2013, DongPaez2022, Donlon2024}. As the debris phase mixes, the loops wind up into a series of nested and thinner folds, also called chevrons \citep{Belokurov2023}, whose number and spacing depend on the time since the merger and the gravitational potential \citep{Quinn1984,SandersonHelmi2013, DongPaez2022,Davies2023, Donlon2024}. The orbit of a massive satellite also decays due to dynamical friction, so stars stripped at later times are deposited at smaller apocenters (e.g., \citealt{Naidu2021, 2022ApJ...926..203V}). The phase space structure of a merger's debris therefore encodes both when the merger happened and how the progenitor sank.

The first shell-like structures found in the Milky Way were identified in \textit{Gaia} DR3 \citep{Belokurov2023}. A series of thin chevrons in the $(r,v_r)$ plane were identified using nearby stars with \textit{Gaia} radial velocities with $ r\in [4,12]~\rm{kpc}$. \citet{Dillamore2023, Dillamore2024} showed that the inner halo chevrons may not be merger debris, but resonances of the Galactic bar which can form similar overdensities from an initially smooth halo. These chevrons have subsequently been used to constrain the bar's deceleration \citep{2026arXiv261125039A}. In favor of the bar origin, the local chevrons are seen over a wide range of metallicities  \citep{2025MNRAS.541..214D}. Most recently, \citet{Zhu2026} argued that neither mergers nor bar resonances alone can explain the inner chevrons.

The origin of the chevrons rests on a sample of stars within a few $\rm{kpc}$ of the Sun, where radial velocities from \textit{Gaia} DR3 are available with reliable distances. This is also a range where bar resonances are expected to be especially important. The apocenters expected for the bulk of the GSE debris are more distant, and there the radial phase space has not been mapped directly.

In this paper we use \textit{Gaia} DR4 \citep{GaiaDR4} to map the radial phase space of the halo beyond the solar neighborhood. 
We use a catalog of red giants with measured line-of-sight velocities and spectro-photometric distances. The distances are predicted from \textit{Gaia} XP-derived synthetic colors by a model trained on giants with parallaxes and on members of star clusters and dwarf galaxies. We detect two nested shells in $(r,v_r)$ at $13$ and $23~\rm{kpc}$, and find they can be explained with a simple model for phase-mixed debris. We explore the metallicity dependence of the shells, set limits on their stripping time, and test whether a decelerating bar is capable of producing such pronounced features. 

The paper is organized as follows. In \S\ref{sec: data} we describe the data selection. In \S\ref{sec: shell_detection} we present the shells in the data. In \S\ref{sec: model} we describe a dynamical model  for the shells and present its fit, including dependence on metallicity and the constraint on stripping time. We then measure the density profile of the giants from star counts alone and compare its breaks to the fitted apocenters. In \S\ref{sec: discussion} we discuss the dynamical interpretation of the shells and the effect of the bar, and we summarize our results in \S\ref{sec: summary}.

\section{Sample Selection}
\label{sec: data}

We use a catalog of red giants with 6D phase-space coordinates from \gaia\ DR4
\citep{GaiaMission2016, GaiaDR4}. 
Our methodology draws on techniques from \cite{Andrae2023} and \cite{Chandra2023}, and will be fully described in a future publication (Chandra et al., in prep). 
Briefly, candidate giants off the plane ($|b| > 10^\circ$) are selected with a color-dependent parallax cut guided by MIST isochrones \citep{Choi2016} to select stars with absolute magnitudes $M_\mathrm{G}$ inconsistent with being dwarf stars. 
Synthetic photometry is calculated using \textit{Gaia} DR4 XP spectra \citep{dr4xpphot} in a variety of medium and narrow bands, and corrected for extinction using the \cite{Schlegel1998} dustmaps updated by \cite{Schlafly2011}. 
Where available, infrared photometry from CatWISE is used to augment the dataset \citep{Eisenhardt2020}. 
We use a gradient-boosted tree `XGBoost' model \citep{ChenG} to infer stellar temperatures, surface gravities, and metallicities from the photometric measurements, trained on ground-truth data from the H3 Survey \citep{Conroy2019} and APOGEE DR17 \citep{apogee}. 
A companion model predicts the probability of a star being a $\log{g} < 3.5$ giant $P_\mathrm{giant}$, which we use to further purify our dataset. 
This produces a sample of $\approx 11$~million candidate giants with well-measured parameters. 

Spectro-photometric distances are inferred with a model similar to that of \cite{2019AJ....158..147H}, with the absolute magnitude $M_\mathrm{G}$ being predicted from a linear model over the feature vector of XP-derived synthetic photometric colors. 
In addition to the linear term, we add a small $64\times64$ neural network trained on the same features. 
The training set consists of a random subset of 1~million field giants with measured parallaxes, as well as $7000$ members of star clusters and dwarf clusters to anchor the distance scale. 
Five models are trained on five random disjoint folds of the data, with the reported distances being the ensemble average prediction and standard deviation across models.

\begin{figure}
    \centering
    \includegraphics[width=.9\linewidth]{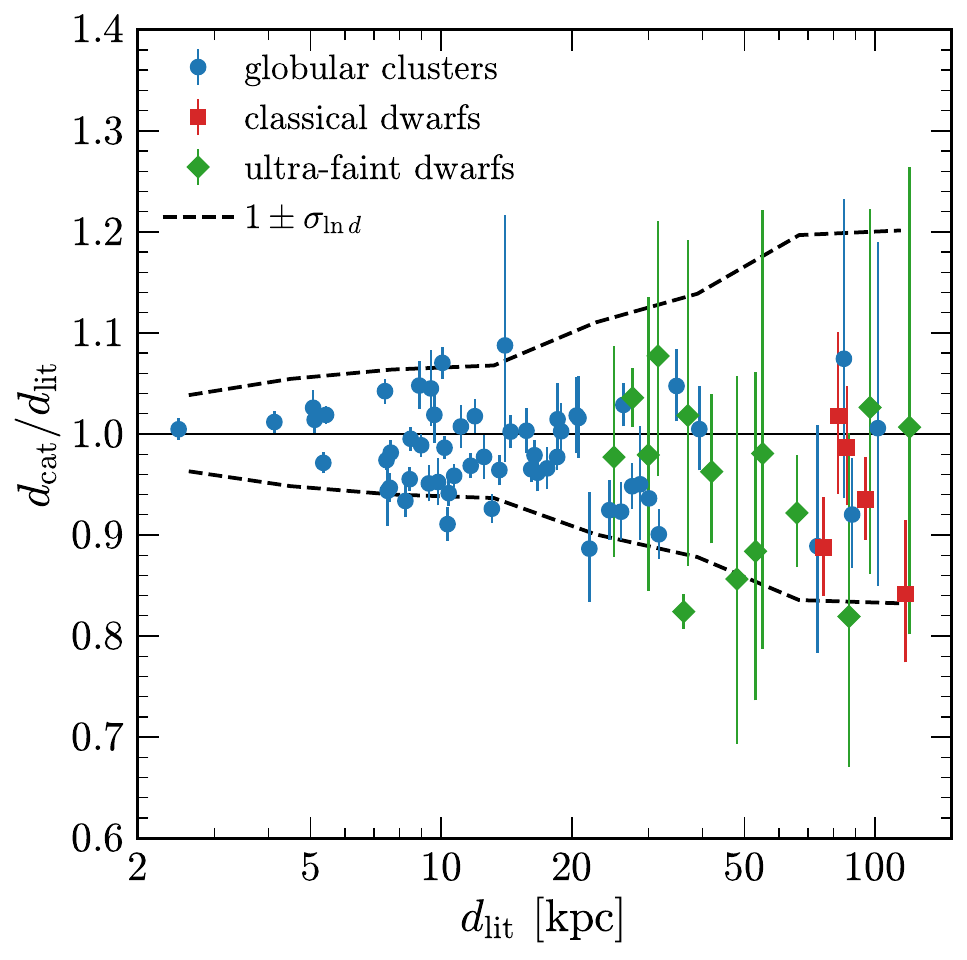}
    \caption{Validation of the spectro-photometric distance catalog used here, comparing distances inferred by our model to literature values for clusters and dwarf galaxies. 
    Dashed lines show the median reported catalog uncertainty as a function of distance, and error bars indicate the measured scatter in reported distances for each system.}
    \label{fig:dval}
\end{figure}

Figure~\ref{fig:dval} shows predicted distances for members of dwarf galaxies and clusters compared to their literature values. 
All predictions shown are out-of-fold, i.e. calculated only using a subset of models that did not use a given star in its training set. 
We used this sample to fit two simple re-calibrations to the overall distance scale and reported uncertainties as a function of \textit{G} magnitude --- in practice, these are $\lesssim 10\%$ corrections to the raw outputs. 
The calibrated distance scale is overall unbiased out to $\approx 100$~kpc, and the reported uncertainties match the observed scatter.

We transform to a right-handed Galactocentric frame with \texttt{astropy} \citep{astropy2013, astropy2018, astropy2022},
adopting a solar Galactocentric distance $R_0=8.122$\,kpc \citep{Gravity2018}, a solar height
$z_\odot=20.8$\,pc \citep{BennettBovy2019} and a solar velocity
$\boldsymbol{v}_\odot=(12.9, 245.6, 7.78)$\,\kms\ \citep{DrimmelPoggio2018}.
Throughout this paper, $r$ is the Galactocentric spherical radius, $v_r$ the radial velocity in that frame,
$v_\phi$ the azimuthal velocity, $L_z$ the angular momentum about the Galactic rotation axis, and $L$
the total angular momentum.

\subsection{Quality cuts and masks}

We keep stars that pass the catalog's distance-quality flag and are not flagged as members of satellites or of the Magellanic Clouds, and require $\sigma_d/d<0.3$ and $|v_r|<600$~\kms. To ensure reliable distances we keep only luminous giants with $\log g<1.8$ or stars with parallax signal-to-noise $>5$. We then remove known bound and unmixed structures:
\begin{enumerate}
\item The Magellanic Clouds, by excluding stars within $30^\circ$ of the LMC and $15^\circ$ of the SMC.

\item Stars within the angular footprint of the tidal radius, $\theta_t = r_t/d_\odot$, of Milky Way globular clusters from \citet{2018MNRAS.478.1520B}.

\item The Sagittarius (Sgr) dwarf and stream, by removing stars with $|B_{\rm Sgr}|<20^\circ$ in the Sgr stream coordinates of
\citet{LawMajewski2010} that have on-sky positions, tangential velocities, and distances close to simulated Sgr star particles from \cite{Vasiliev2021}, using generous selection tolerances inflated by per-star uncertainties. 
This conservative cut removes all plausible on-sky overdensities associated with Sgr, and leaves no Sgr overdensity in the angular momentum plane $L_Y$--$L_\mathrm{Z}$ \citep{Johnson2020a}.

\end{enumerate}

These cuts leave 4.4 million stars. Our results are not sensitive to the Sgr or cluster masks. Adopting the angular-momentum based cuts from \citep{Johnson2020a} or \cite{Chandra2026} does not alter our conclusions.

\subsection{The radial, GSE-like halo}\label{sec: selection_gse}

\begin{figure*}
    \centering
\includegraphics[width=.95\linewidth]{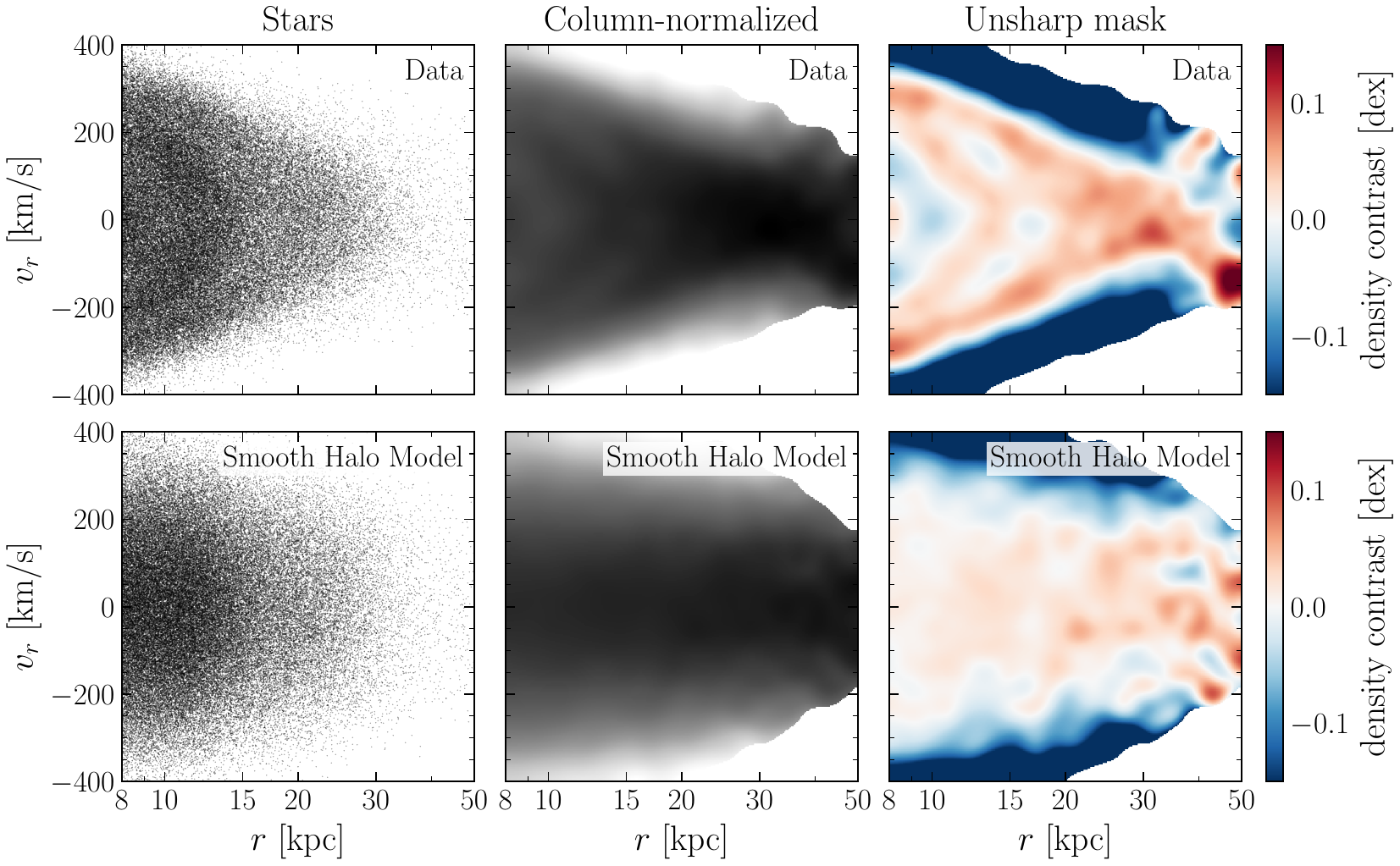}
    \caption{Detection of radial shells with \textit{Gaia} DR4 data. \textbf{Top row:} the radial GSE-like selection. The left panel shows the distribution of stars in $(r,v_r)$. Faint over and underdensities can be seen in the star distribution. The middle panel shows the smoothed column normalized density of the left panel. The gray scale shows $\log_{10}p(v_r|r)$ ranging from -4.4 (white) to -2.4 (black). Right: unsharp mask of the column normalized density. Two nested shells stand out in the data near 14 and 23~\rm{kpc}.
    \textbf{Bottom row:} a smooth, phase-mixed halo model observed with the same distance errors and cuts as the data, and drawn with the data's number of stars at each radius. Its column normalized panel (middle) and unsharp mask (right) show no excess coherent structure as seen in the data.} 
     \label{fig: data_smooth_diff}
\end{figure*}

To isolate halo stars on near-radial orbits we require
\begin{equation}\label{eq: halo_cut}
|L_z|<700\ \kpckms, \qquad |v_\phi|<100\ \kms,
\end{equation}
which removes disk orbits and selects the low-angular-momentum population in which the GSE dominates
\citep{Belokurov2018}.
We will consider a fiducial GSE-like metallicity window of 
\begin{equation}
-1.6<\feh<-0.9,
\label{eq:fehcut}
\end{equation}
around the peak of the GSE metallicity distribution \citep{2019MNRAS.482.3426M, Naidu2020, Naidu2021, Feuillet2021, Hasselquist2021}. The dependence on this window is explored in \S\ref{sec: metallicity_dependence}.
The selection contains 205,273 stars, of which 84,101 are within $r \in [8,50]~\rm{kpc}$ with $\vert v_r \vert < 400~\rm{\kms}$.
Only 165 stars in the selection lie beyond 50~\rm{kpc}, which sets the outer limit of the analysis.

\section{Radial Shells of the GSE Debris}\label{sec: shell_detection}

\subsection{Expected Structure of a GSE Shell}
In a spherical potential $\Phi(r)$, a star of energy $E$ and angular momentum $L$ satisfies
\begin{equation}
v_r^2 = 2\left[E-\Phi(r)\right]-\frac{L^2}{r^2},
\label{eq:vr}
\end{equation}
so in the $(r, v_r)$ plane it travels around a closed curve, symmetric about $v_r=0$.
For near-radial orbits ($L\rightarrow0$) the curve depends on $E$ alone, or equivalently on  the star's apocenter, $r_{\rm apo}$, through
$E \approx \Phi(r_{\rm apo})$.
Debris with a narrow spread in energy therefore appears as a loop that opens towards small radii (pericenter), where
$|v_r|$ is largest, and wraps around at $(r,v_r) = (r_{\rm apo}, 0)$. More recently stripped debris can have a strong energy gradient, and thus turns around at $v_r > 0$, as stars have not had enough time to sort out by apocenter yet.

\subsection{Detection of Radial Shells in \textit{Gaia} DR4}

The top left of Fig.~\ref{fig: data_smooth_diff} shows the GSE-like selection between 8 and 50~\rm{kpc}. We plot a smoothed column normalized distribution $p(v_r|r)$ (top middle). To compute this, we bin the stars on a $256 \times 256$ grid, uniform in $\ln r$ over $8$--$50~\rm{kpc}$ and in $v_r$ over $\pm 400~\kms$, and smooth the counts with a Gaussian kernel of width $0.057$ in $\ln r$ and $25~\kms$. We then normalize the smoothed counts at each radius to obtain $p(v_r | r)$. Regions where the kernel contains fewer than 20 stars are left blank. In both the star panel and the smoothed histogram, a faint overdensity can be seen at $\sim 13~\rm{kpc}$, followed by an underdensity at $\sim 15~\rm{kpc}$ and an overdensity $\sim 25~\rm{kpc}$.

\begin{figure}
\centering
\includegraphics[width=.42\textwidth]{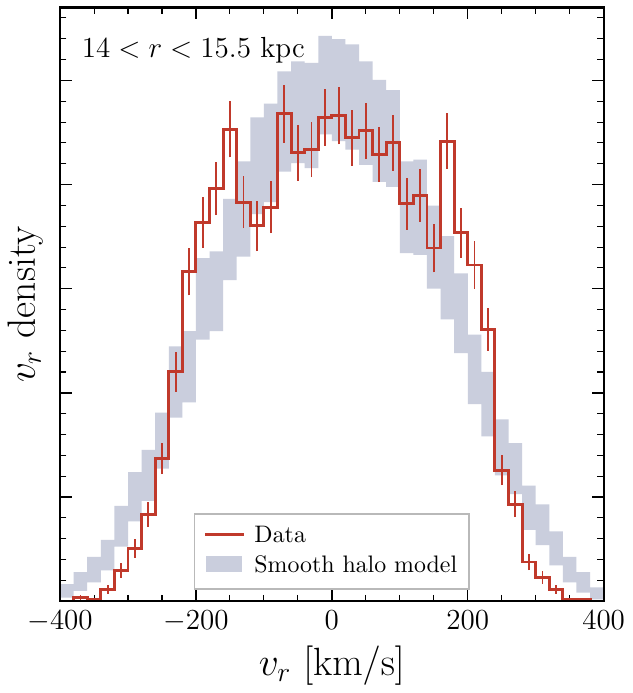}
\caption{Distribution of radial velocities for stars at $14<r<15.5~\rm{kpc}$ in the GSE-like star selection with Poisson error bars (red). The blue band (95\% interval) is the smooth halo model of Fig.~\ref{fig: data_smooth_diff} in the same slice, with many downsamplings to the data's number of stars. The data have excess shoulder-like peaks at $\vert v_r \vert \approx 160~\kms$.}
\label{fig: v_r_slice}
\end{figure}

To further expose these faint structures we apply an unsharp mask built from two kernel density estimates of the stars in $(\ln{r}, v_r)$. We use the same binning and smoothing as the middle panel, and also smooth the same counts with a wider Gaussian of standard deviation of $0.17$ in $\ln{r}$ and 60~\kms\ in $v_r$. Each smoothed map is then column normalized, and the unsharp mask is $\log_{10}p(v_r|r)_{\rm sharp} - \log_{10} p(v_r|r)_{\rm smooth}$. We also subtract the median of the final result, and leave the map blank in bins with fewer than 20 effective stars under the narrow Gaussian. The filtered map is shown in the top right of Fig.~\ref{fig: data_smooth_diff}, highlighting the shell-like structures.

For comparison, in the bottom row of Fig.~\ref{fig: data_smooth_diff} we plot simulation data of a smooth, phase-mixed stellar halo. The model, for illustration only, is a double power law distribution function \citep{2015MNRAS.447.3060P}, sampled to be in equilibrium with \texttt{MilkyWayPotential2022} from \texttt{gala} \citep{gala}. We add the same distance errors, cuts, and number of stars at each radius as the data. The only coherent structure in the smooth halo model is the outer blue envelope in the unsharp mask, where the wide Gaussian spreads stars into a low density region.

Comparing the top to bottom rows, it is clear that there are coherent features present in the data that are not in the smooth halo model. The dominant feature is a radial arc that starts at $\vert v_r \vert \approx 300~\rm{\kms}$ and converges as a function of radius to $v_r = 0$ between $20-30~\rm{kpc}$. Nested within this is another coherent shell-like feature starting at $|v_r|\approx 200~\rm{\kms}$ and converging to $v_r = 0$ near $r\approx 14~\rm{kpc}$. Both features appear visually symmetric about $v_r = 0$. Additionally, between each loop the unsharp mask is underdense. We note that column normalizing and
subtracting a smooth model can push the turnaround
of the features further out than they actually are. Our dynamical modeling in \S\ref{sec: model} will account for this.

We plot another slice of the data in Fig.~\ref{fig: v_r_slice}. Here we select stars within 14-15.5~\rm{kpc} and plot a histogram of their radial velocity (red; Poisson error bars). We also downsample the smooth halo model of Fig.~\ref{fig: data_smooth_diff} many times in the same distance slice, and plot the 95\% interval of velocity histograms. Using only velocities, we see that the data have excess peaks at $\vert v_r \vert\approx 160 \kms$ not present in any realization of the smooth model. This highlights that there is an enhancement of fast moving stars at small $r$, which must eventually reach their apocenters at larger distances.


\section{Model}
\label{sec: model}

Here we forward model the $(r, v_r)$ histogram with a simple model for the stellar halo and phase-mixed debris. We use action-angle coordinates to simplify the dynamics of phase-mixing and assume spherical symmetry for simplicity. We bin the data on a grid consisting of $32$ logarithmic bins in $r$ between 8 and 50~\rm{kpc} and 32 bins of 25~\kms\ in $v_r$ over $|v_r|<400$~\kms.

\subsection{Assumptions}\label{sec: assumptions}
We adopt a sphericalized version of the \texttt{MilkyWayPotential2022} model of \texttt{gala} \citep{gala}. We take the monopole
($l_{\max}=0$) of its disk, bulge, nucleus and dark-halo components, evaluated with the \texttt{Multipole} expansion of
\textsc{Agama} \citep{Vasiliev2019}.
In a spherical potential $E$, $L$ and the orbital plane are conserved, and an orbit can be labeled by $(r_{\rm apo}, L)$,
with $E = \Phi(r_{\rm apo})+L^2/2r_{\rm apo}^2$. We neglect the flattening of the disk and halo, which can be explored in future work. 

For the orbit population, a star is specified by its apocentre, its angular momentum $L$, the inclination $i$ of its orbital plane, and three
orbital angles $(\theta_r, \theta_\phi, \theta_z)$.
We assume the following:

\begin{enumerate}
\item the angles are uniform so that the population is fully phase-mixed (relaxed in \S\ref{sec: timing}).

\item $L$ is uniform between 0 and 800~\kpckms, matching the near-radial selection of Eq.~\ref{eq: halo_cut}.
\item Orbital planes are isotropic, with $\cos i$ uniform on $(-1, 1)$.
\end{enumerate}

These assumptions are independent of apocenter. Once the apocenter distribution is specified, we have a full orbit model in which $L$, $i$, and $r_{\rm apo}$ can be sampled jointly.

We note that the uniform prior on $L$ is an approximation, since the selection of Eq.~\ref{eq: halo_cut} is on $L_z$ and $v_\phi$ and not on $L$. We have checked that extending the prior to larger $L$ changes neither our conclusions nor the locations and widths of the shell in the fitted model (\S\ref{sec: model}).

\subsection{Distribution of Apocenters}
\begin{figure*}
\centering
\includegraphics[width=\textwidth]{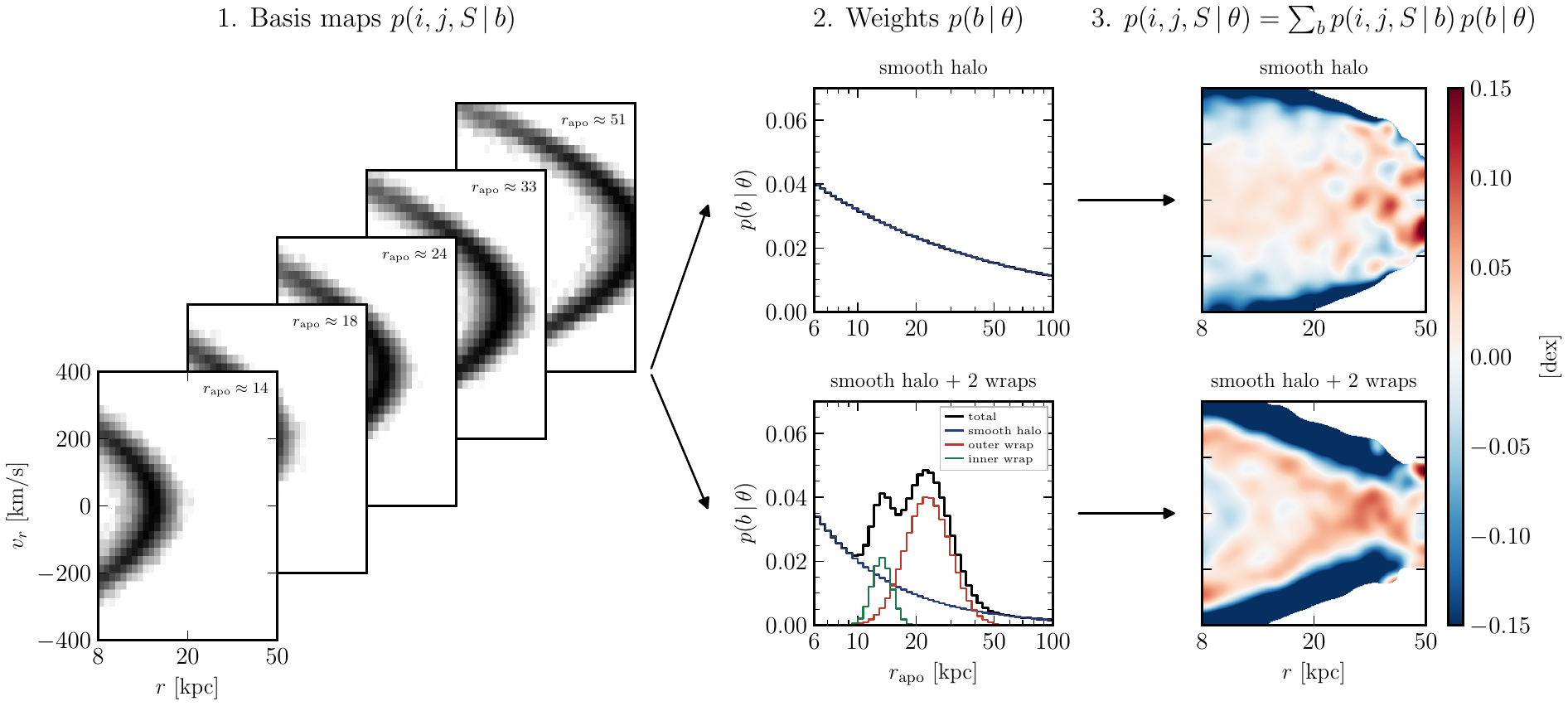}
\caption{How the model is evaluated. (1) In each apocenter bin $b$, we draw phase-mixed orbits from the assumed distribution of $L$ and orbital planes, and mock-observe them with distance errors and the sample cuts, and histogram them on the data grid. (2) The weights $p(b|\theta)$, i.e. the fraction of stars with apocenters in each bin before any selection, for the best-fitting smooth halo (top) and smooth halo plus two shells (bottom). (3) The resulting model maps. For display, each is drawn as a Poisson realization with the data's number of stars and unsharp-masked.}
\label{fig: basis_maps}
\end{figure*}

With the distributions of \S\ref{sec: assumptions} fixed, the model can be defined entirely in terms of apocenters. For the stellar halo, we assume a power-law for the apocenter distribution. We will also allow for $K$ pileups in apocenters, each of which is characterized by a mean radius and spread. The probability density of apocenters is then
\begin{equation}
p(\ln r_{\rm apo}|\theta)\ =f_0  \left(c_\alpha r_{\rm apo}^{\alpha}\right) +\sum_{k=1}^{K}f_k
\mathcal{N}(\ln r_{\rm apo}|\mu_k,\sigma_k)
\label{eq: prapo}
\end{equation}
where $\sum_{k=0}^{K}f_k=1$ are mixture weights and $\mathcal{N}(x|\mu,\sigma)$ is a Gaussian distribution with mean $\mu$ and standard deviation $\sigma$. The constant $c_\alpha$ normalizes the power law between 6 and 100~kpc so it integrates to one.
The model parameters are
$\theta=(\alpha, \{\mu_k, \sigma_k, f_k\})$.
Each Gaussian component represents debris deposited around one orbital energy, and produces one shell centred on
$r_{\rm apo}=e^{\mu_k}$ with width $\sigma_k$.
For the stellar halo, the slope is defined per unit $\ln r_{\rm apo}$, so that $dN/dr_{\rm apo}\propto r_{\rm apo}^{\alpha-1}$ for the smooth part. We will allow for $\alpha \in [-3,1]$.
The fraction of stars in component $k$ is $f_k$, with $f_0$ the smooth halo. We discretize $\ln r_{\rm apo}$ into 44 bins $b$ from 6 to 100~kpc, and write
$p(b|\theta)$ for the probability that a star's apocenter falls in bin $b$. Discretizing Eq.~\ref{eq: prapo} into apocenter bins gives us
\begin{equation}
p(b|\theta)=f_0\frac{r_b^{\alpha}}{\sum_{b'}r_{b'}^{\alpha}}
+\sum_{k=1}^{K}f_k\frac{\mathcal{N}(\ln r_b|\mu_k,\sigma_k)}{\sum_{b'}\mathcal{N}(\ln r_{b'}|\mu_k,\sigma_k)},
\label{eq:pb}
\end{equation}
normalized so that $\sum_b p(b|\theta)=1$. The fraction of stars in bin $b^*$ is then simply $p(b^*|\theta)$.
These fractions refer to all stars with $6<r_{\rm apo}<100$~kpc and
$L<800$~\kpckms\ before any additional selection.

\subsection{Constructing mock-observations}
\label{sec:basis}

Let $(i, j)$ label a cell $(r_i, v_{r,j})$ of the data grid, and let $S$ denote the event that a star passes the $\vert L_z \vert$ and $\vert v_\phi \vert$ selection outlined in \S\ref{sec: selection_gse} and the latitude cut $\vert b \vert > 10^\circ$ (\S\ref{sec: data}). For each apocenter bin we compute the joint probability $p(i, j, S|b)$ that a star with apocenter
in bin $b$ is both selected and observed in cell $(i, j)$, by Monte Carlo sampling with $6 \times 10^{4}$ stars per bin. The procedure is as follows:
\begin{enumerate}
\item Draw $\ln~r_{\rm apo}$ uniformly within the bin, and $L$ and $\cos i$ from the distributions in \S\ref{sec: assumptions}.

\item Compute the radial action $J_r$ of the orbit with the \textsc{Agama} \texttt{ActionFinder}, and set
$J_\phi=L\cos i$ and $J_z= L - |J_\phi| = L (1-|\cos i|)$.

\item Draw the three angles uniformly and map actions and angles to positions and velocities with the
\textsc{Agama} \texttt{ActionMapper}.

\item Observe each star from the Sun. Multiply its heliocentric distance by the error term $e^{\sigma\epsilon}$ with
$\epsilon\sim\mathcal{N}(0, 1)$ and $\sigma = \sigma_d/d$ of a randomly chosen real star at a similar distance. The tangential velocity is also scaled by the same factor. We keep the true line-of-sight velocity because its uncertainty is small compared with the 25 km/s velocity bins and the width of the loops. We then recompute $(r, v_r, L_z, v_\phi)$ and apply the cuts $|b|>10^\circ$,
$|L_z|<700$~\kpckms\ and $|v_\phi|<100$~\kms.

\item Histogram the surviving stars on the same grid as the data and divide by the number of stars drawn.

\end{enumerate}

The predicted probability that a halo star survives the data cuts and falls in cell $(i, j)$ is then
\begin{equation}\label{eq: mix}
p(i, j, S|\theta)=\sum_{b} p(i, j, S|b) p(b|\theta).
\end{equation}
In words, the model for the distribution of stars in $(r, v_r)$ is a sum over apocentre bins. For each bin $b$, we take the fraction of its stars that survive our cuts and land in each cell, $p(i,j,S|b)$, and multiply it by the weight of that bin under the model, $p(b|\theta)$. Because $p(i,j,S|b)$ does not depend on $\theta$, changing the model parameters only reweights these maps. We therefore call $p(i,j,S|b)$ a basis map, and pre-compute a basis map for each of the 44 apocenter bins.

Fig.~\ref{fig: basis_maps} illustrates the model. For each apocenter bin we sample phase-mixed orbits with a range of angular momenta and orbital inclinations (\S~\ref{sec:basis}), observe them with the realistic distance errors and our sample cuts, and histogram them on the data grid. This gives one basis map $p(i,j,S|b)$ per bin. Panel 1 shows a selection of five basis maps spanning $14-51~\rm{kpc}$. Importantly, the basis maps do not depend on the model parameters $\theta$, but they do depend on the apocenter bin $b$.  In Panel 2, we show the weights of the basis maps $p(b|\theta)$. This distribution encodes the fraction of apocenters in each radial bin $b$. If there are shells, there will be an enhancement of apocenters at the shell's typical apocentric radius. For given parameters $\theta$, the model is a reweighting of the basis maps. This is shown in Panel 3. Here the basis maps are weighted by the apocenter distribution in each bin, and summed, to give $p(i,j, S | \theta)$. The actual likelihood uses the column normalized version of this distribution directly to convert the observed star count in each cell to a likelihood value. For visualization, we draw a Poisson realization with the data's number of stars in each radial column and unsharp-mask it as we do the data (Fig.~\ref{fig: data_smooth_diff}). This gives Panel 3 of Fig.~\ref{fig: basis_maps}.

\subsection{Likelihood}
Because the radial distribution of stars is set largely by the survey selection, which depends on position and brightness but not directly on radial velocity, we fit the conditional distribution $p(v_r|r)$ (i.,e., the column normalized $r-v_r$ distribution) rather than the joint distribution of $r$ and $v_r$. The probability of a star's radial velocity is given by
\begin{equation}
p(v_{r,j}|r_i, S, \theta)=\frac{p(i, j, S|\theta)}{\sum_{j'}p(i, j', S|\theta)}.
\label{eq: cond}
\end{equation}
Because we condition on $r$, the constraints come from the shape of the radial velocity distribution at each distance, from both the shells and the smooth halo, rather than from the number of stars at each radius.

\begin{figure*}
\centering
\includegraphics[width=0.9\textwidth]{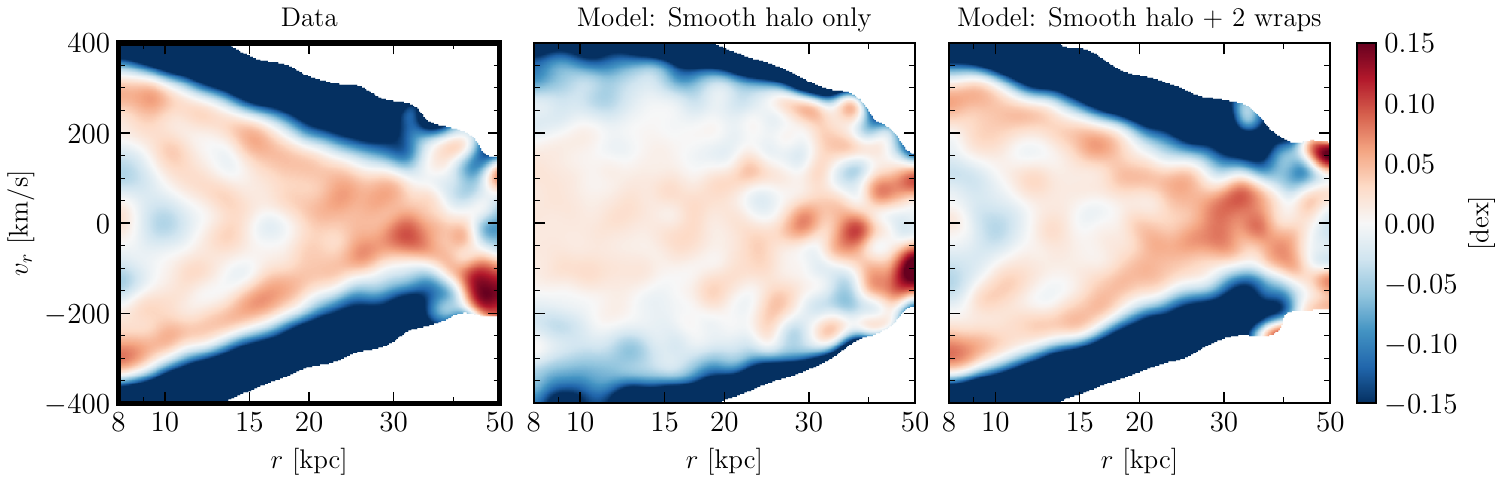}
\caption{The best fit model for $K=2$ shells. Left: unsharp mask of the data for comparison (same as Fig.~\ref{fig: data_smooth_diff}). Middle: unsharp mask of the best fit smooth model $K=0$. Right: unsharp mask of the best fit model with a smooth halo and two shells. Model panels are Poisson realizations with the same number of stars as the data.}
\label{fig: model}
\end{figure*}

The likelihood is a product over stars. If $N_{ij}$ stars belong to bin $i,j$, the log-likelihood is then  
\begin{equation}
\ln\mathcal{L}(\theta)=\sum_{i,j}N_{ij} \ln p(v_{r,j} | r_i, S, \theta).
\label{eq:like}
\end{equation}
We maximize $\ln\mathcal{L}$ with Powell's method followed by Nelder--Mead, from several starting points, for $K=0$, 1 and 2.

\subsection{Fitted Model}\label{sec: fitted_model}
\begin{figure*}
\centering
\includegraphics[width=.9\textwidth]{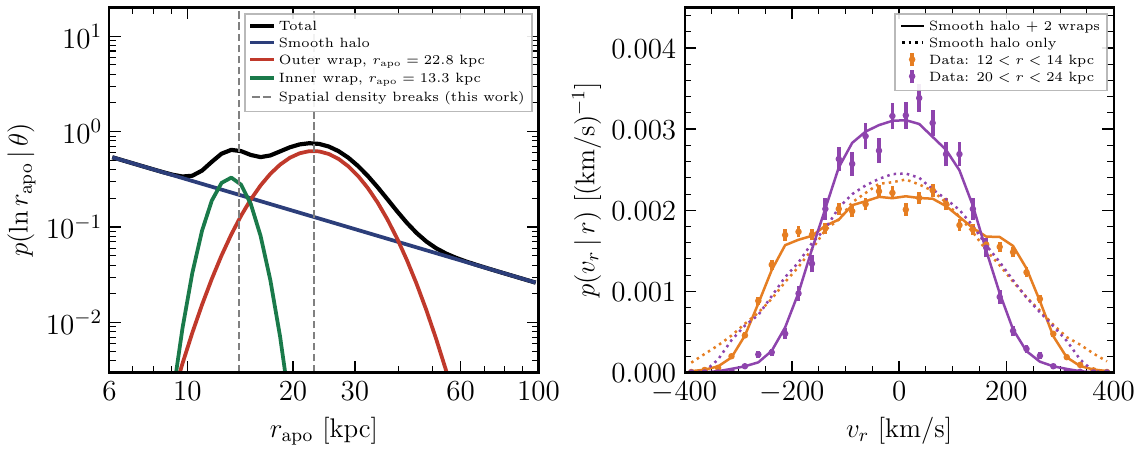}
\caption{\textbf{Left:} the best fit apocenter distribution and its three components: the smooth halo (blue), inner shell (green), and outer shell (red). Vertical lines indicate the density breaks from the completeness corrected purely spatial sample in \S\ref{sec: density_breaks}. The spatial breaks are consistent with the kinematically detected shells in our forward model, which does not use radial density information \textbf{Right:} Radial velocity distributions in two radial ranges, each just inside the turnaround of one shell: $12<r<14$~kpc for the inner shell and $20<r<24$~kpc for the outer shell. Points show the data with Poisson errors. Solid lines show the best-fit model with two shells and dotted lines the smooth halo alone. The two-shell model, built from phase-mixed orbits in a spherical potential, reproduces the shape of both distributions.}
\label{fig: r_apo_distribution}
\end{figure*}

Fig.~\ref{fig: model} compares the column normalized unsharp masked data (left) with the best fit smooth ($K=0$; middle) and two-shell ($K=2$; right) models. For display, each model panel is a Poisson realization with mean $N_i \cdot p(v_{r,j}|r_i,\theta)$ in cell $(i,j)$, where $N_i$ is the observed number of stars in radial bin $i$, so that the model sets only the velocity distribution at each radius, as in the likelihood. An unsharp mask is applied to the column normalized Poisson draw in the same way as the data. The smooth halo reproduces the outer velocity envelope and the blue band along it, but has no shells. With two components the model reproduces both loops, including their widths, and the underdense interiors.

The best-fit model has a smooth halo component with slope $\alpha = -1.09$ and mixture weight $f_0=0.48$. The outer shell has $r_{\rm apo}= 22.8~\rm{kpc}$, width $\sigma=0.27$ in $\ln r_{\rm apo}$ (corresponding to a physical width of roughly $\pm 6~\rm{kpc}$) and mixture weight $f_{\rm outer}=0.42$. The inner shell has $r_{\rm apo}= 13.3~\rm{kpc}$, width $\sigma=0.12$ (corresponding to a physical width of roughly $\pm 1.6~\rm{kpc}$) and mixture weight $f_{\rm inner}=0.10$. To quantify the preference for radial shells over the smooth halo, we compute $\Delta\ln\mathcal{L}$ between models with and without the shells. One shell improves the log-likelihood by $\Delta\ln\mathcal{L}=4872$, and the second by a further 214. Both shells are therefore highly significant features beyond the smooth halo. Bootstrap resampling of the data and of the basis maps gives statistical uncertainties $\pm 0.1~\rm{kpc}$ on both apocenters and $\pm 0.01$ on the widths in $\ln{r_{\rm apo}}$.

We note that the shells in the unsharp-masked data (Fig.~\ref{fig: model}) appear at larger radii than the fitted $r_{\rm apo}$, most noticeably for the outer shell. This is only a display effect, which we explain below. First, the smoothed map subtracted in the unsharp mask is built from the data, so it includes part of the shell. Because the density falls steeply with radius, the difference is largest on the outer edge of the shell rather than at its center. This shifts overdensities outwards slightly. Second, the column normalization upweights the few stars near each shell's turnaround at large $r$, where the background is sparse, which pushes the apparent feature further out. Neither effect enters the fit, because the likelihood compares the raw counts with the model directly, not through the unsharp mask.

We show the best-fit apocenter distribution in the left panel of Fig.~\ref{fig: r_apo_distribution}. The blue curve represents the smooth halo, with green and red indicating the inner and outer shells, respectively. Vertical dashed lines are placed at the locations of the radial breaks detected from a purely spatial fit of completeness corrected giants from \S\ref{sec: density_breaks}. These breaks are measured from star counts alone, without any velocity information, as opposed to our forward model which only uses velocity distributions at different distance slices. Both spatial breaks are consistent with the locations of the apocentric pileups. 

The shells can also be compared to the breaks that \citet{Han2022} found in the density of GSE debris, using a different sample and method. Their breaks are defined in a flattened radius at $r_q \approx 12$ and $28~\rm{kpc}$, which correspond to spherically averaged distances of $10$ and $24~\rm{kpc},$ respectively. The outer breaks agrees with our outer shell location, though our inner shell at $\approx 13~\rm{kpc}$ lies beyond their inner break. This difference may reflect how the break is defined between our work and theirs. In \citet{Han2022} the breaks lie on triaxial ellipsoids, so the break radius varies with direction. Our work assumes a spherical potential. We note, however, that even in a spherical potential the density of apocenters on the sky can be aspherical. However, our fit is insensitive to the assumed shape of the debris, since $p(v_r | r)$ does not depend on the orientation of an orbit in a spherical potential.

In the right panel of Fig.~\ref{fig: r_apo_distribution} we plot the radial velocity distribution in two narrow ranges of radius, each just inside the turnaround of one shell. For the data, we take the stars that fall in this radial range and histogram their $v_r$ in $25~\rm{km/s}$ bins. Error bars are Poisson. The model gives the distribution of $v_r$ in each radial bin, $p(v_r|r_i,\theta)$, rather than over a range of radii. To compare with the data over a range, we sum these distributions over the radial bins in the range, weighting each by its observed number of stars $N_i$, as in the likelihood: $p(v_r|r_1<r<r_2)\propto\sum_{i} N_i p(v_r|r_i,\theta)$. At $12<r<14$~kpc, stars of the inner shell are near their apocenters and pile up around $v_r=0$, while stars of the outer shell pass through on their way in and out at $|v_r|\approx200$~km/s. Together a distribution with shoulders at $\pm 200$~km/s. At $20<r<24$~kpc, the outer shell is turning around, and the distribution is sharply peaked at $v_r=0$. The two-shell model reproduces both shapes. A smooth distribution of apocenters (dotted lines) instead spreads these stars over all velocities and predicts a broader, rounder profile at both radii, similar to Fig.~\ref{fig: v_r_slice} (smooth halo model).

\begin{figure}
\centering
\includegraphics[width=.4\textwidth]{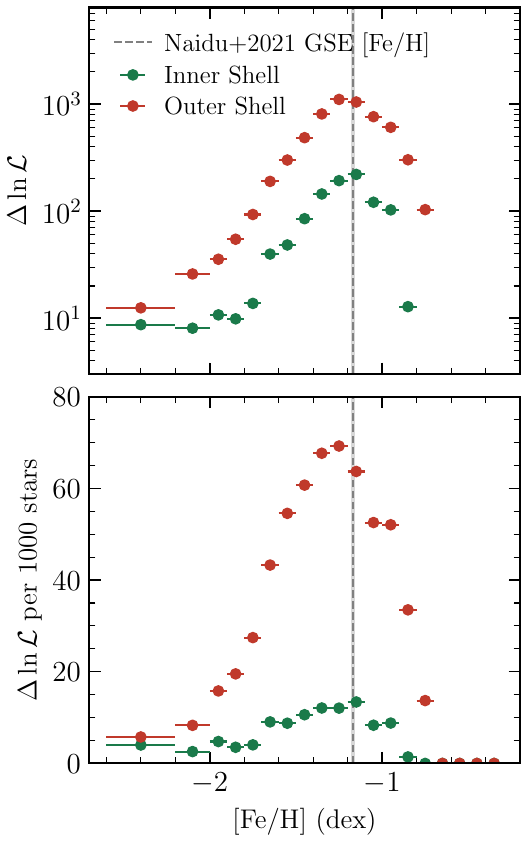}
\caption{\textbf{Top Panel:} Significance of each shell as a function of metallicity. For each \feh\ bin we plot the difference in log-likelihood between when the shell is included and excluded in the fit. Horizontal bars show the \feh\ bins. \textbf{Bottom Panel:} The same quantity divided by the number of stars in each bin, shown as the improvement per 1000 stars. Both shells are most prominent at GSE-like metallicities, and neither is detected for $\feh>-0.7$. We also include the average \feh\ of GSE from \citet{Naidu2021} for comparison (vertical dashed line).}
\label{fig: fe_h}
\end{figure}

\subsection{Metallicity Dependence}\label{sec: metallicity_dependence}

Here we explore the metallicity dependence of the shells using the metallicities predicted by our XGBoost model trained on \textit{Gaia} synthetic colors. If the shells are GSE debris, they should appear most prominently around GSE-like metallicities. To test this, we repeat the fit in narrow bins of metallicity over a wider range than the fit in \S\ref{sec: fitted_model}. We explore $\feh \in [-2.6,-0.3]$ with all other selection cuts unchanged. We use bins of 0.1~dex above $\feh=-2$, and two wider bins below ($[-2.6,-2.2]$ and $[-2.2,-2.0]$) where there are fewer stars. In each bin we fix the centers and widths of the two shells at their best-fit values, so that only the slope of the smooth halo and the mixture fractions $f_k$ are free.

To test how significant each shell is as a function of metallicity, we refit every $\feh$\ bin with that shell removed and compute 
\begin{equation}\label{eq: deltaLnL_k}
    \Delta \ln \mathcal{L}_k = \ln \mathcal{L}_{K=2} - \ln{\mathcal{L}}_{{\rm{ no \ shell } }\ k }.
\end{equation}

This allows us to measure the likelihood improvement when including one of the two shells in our fits. The top panel of Fig.~\ref{fig: fe_h} shows the result. The outer shell improves the fit by up to $\Delta \ln \mathcal{L}_k\approx 1100$, and the inner shell by $\Delta \ln \mathcal{L}_k\approx 220$, with both maxima occurring around $\feh = -1.2$. 

\begin{figure*}
\centering
\includegraphics[width=.95\textwidth]{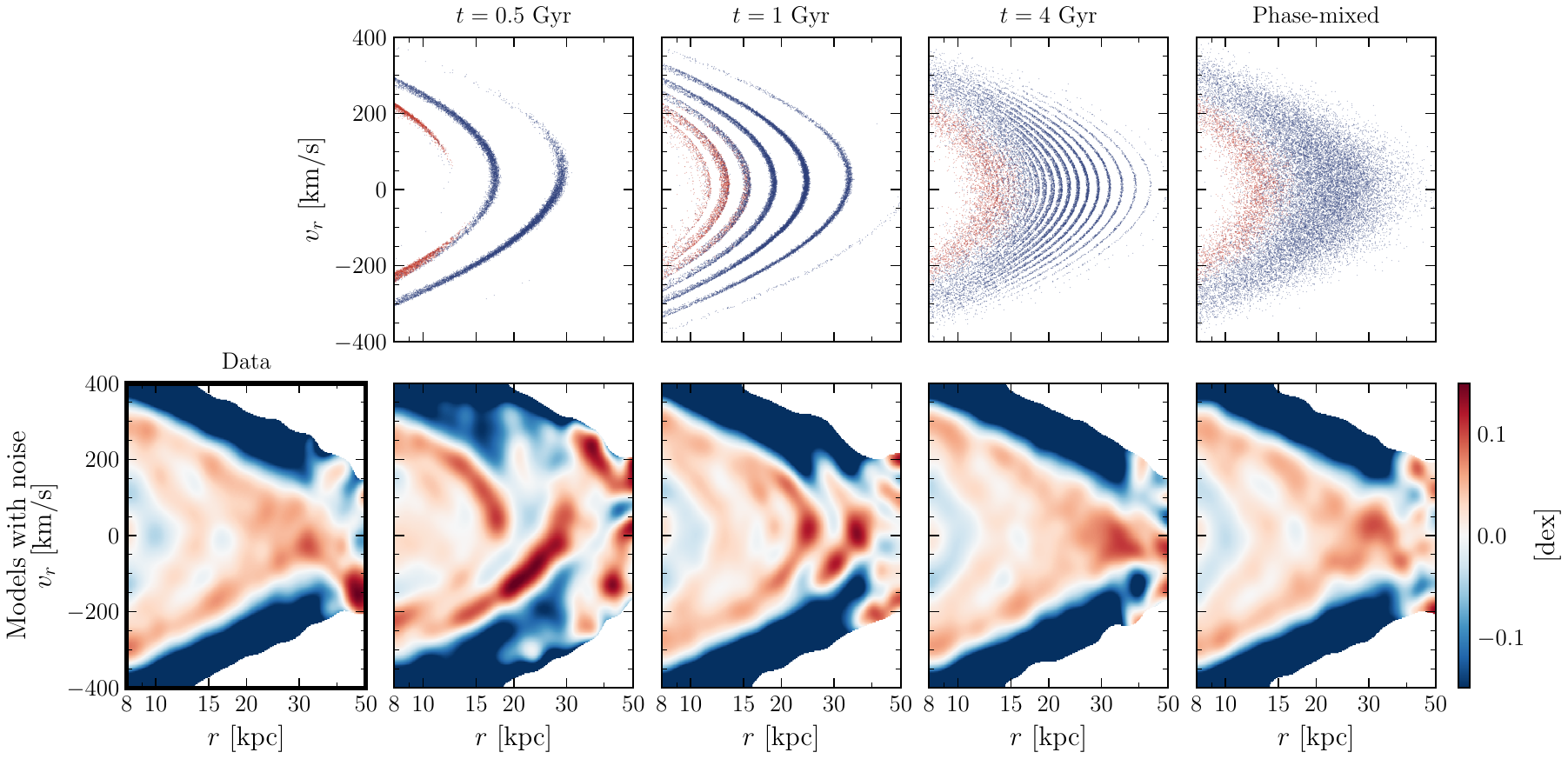}
\caption{How the debris evolves as a function of time, compared to data (bottom left). \textbf{Top rows:} the particles of the two shell model in $(r,v_r)$. The inner shell is shown in red and the outer in blue. Early on, there are steep energy gradients in each shell (i.e. differing radial periods), which sort out into individual tracks over time. \textbf{Bottom:} the unsharp-masked version of the top panels with the same selection and distance errors as applied to the data, with a smooth stellar halo component added. Young debris is inconsistent with the data, while at the noise level of current observations the difference between $4~\rm{Gyr}$ and the phase-mixed model is minimal.  }
\label{fig: models_age_evolve}
\end{figure*}

Because the log-likelihood is sensitive to the number of stars in each bin, we divide by the number of stars in the bin, $N$. The bottom panel of Fig.~\ref{fig: fe_h} shows $\Delta \ln \mathcal{L}_k/N$ (likelihood improvement per star), rescaled to show the improvement per 1000 stars. The outer shell peaks with a log-likelihood improvement of $\approx 70$ per 1000 stars at $\feh = -1.25$, while the inner shell peaks at a log-likelihood improvement of $\approx 13$ per 1000 stars at $\feh = -1.15$. Both are consistent with the mean metallicity of the GSE debris from \citet{Naidu2021}. Towards lower metallicity both the inner and outer shell decline, but are still detected. Toward higher metallicity the inner shell is not detected at $\feh > -0.8 $, while the outer shell is not detected at $\feh > -0.7$. The four bins with $\feh \in [-0.7,-0.3]$ contain between 2000-7500 stars each. In this more metal rich range, stars are concentrated at small radii below $\sim 12~\rm{kpc}$, inside the turnaround radius of each shell. Still, we expect that shell stars will also pass through small radii at high $|v_r|$. If the stars in these bins had the same velocity distribution at each radius as those at $\feh\approx-1.25$, we would expect $\Delta\ln\mathcal{L}\approx90$--$380$ for the outer shell and $\approx30$--$120$ for the inner shell, though neither is detected in these $\feh$ bins.

\subsection{How Long Ago was the Debris Deposited?}\label{sec: timing}
So far we have assumed that the shells are fully phase-mixed. Here we relax this assumption, and consider how the debris would wind up if the two shells were released together near pericenter at a time $t$ ago. Under this assumption, the radial angle today is
\begin{equation}
    \theta_r = \Omega_r\left(r_{\rm apo}, L\right)t + \epsilon,
\end{equation}
where $\epsilon$ encodes the initial spread in angles upon release. To choose a reasonable $\epsilon$, we will consider a small spread in release times $\Delta t$, which gives $\epsilon \sim 2\pi \Delta t / T_r$, where $T_r$ is the radial period. For the nearly radial orbits we consider here, the radial period is $T_r \approx 0.15-0.25~\rm{Gyr}$ with $r_{\rm peri} \approx 1-3~\rm{kpc}$ and $v_{\rm peri} \approx 450~\kms$. Thus, $\Delta t \sim r_{\rm peri} / v_{\rm peri} \approx 4~\rm{Myr}$. These numbers give $\epsilon \sim 0.2~\rm{rad}$ for the initial spread in angles. We also try an initial spread of $0.1-0.5~\rm{rad}$ and find that our results are insensitive to this variation.

\begin{figure}
\centering
\includegraphics[width=.42\textwidth]{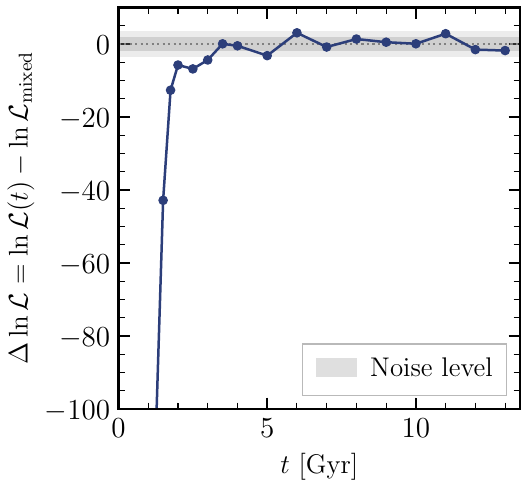}
\caption{Log-likelihood of debris stripped at time $t$ compared to the full phase-mixed shells. Gray bands show the scatter between independent realizations of the models. Dynamically young shells ($t< 2~\rm{Gyr})$ are strongly excluded, and the data set a lower limit of $\lesssim 3~\rm{Gyr}$ on the time since stripping. At the noise level of current data, the model cannot distinguish between $3-4~\rm{Gyr}$ debris and fully phase-mixed shells.}
\label{fig: timing}
\end{figure}

In Fig.~\ref{fig: models_age_evolve} we plot predictions from our model for different times since stripping. For each time, we refit our model to the data for the $K=2$ shell model, and refit the stellar halo component as well. The top panels show the best fit debris at the particle level in ($r,v_r$) without noise. The inner shell is highlighted in red while the outer shell is in blue. At 0.5~Gyr the debris forms sharp arcs which turnaround at $v_r>0$ due to steep energy gradients in each shell. Because higher-energy stars have longer radial periods, the arcs will ultimately wind into several thinner shells, sorted by apocentric radius and energy. Once fully phase-mixed, these arcs blur together, but the two shells remain separate because the difference in their mean energy is larger than their energy spread. The bottom row shows the unsharp-masked, column normalized data (left). The remaining panels show the same unsharp mask applied to a Poisson realization of each best-fit model. The model panels in the bottom row includes our fit of the smooth halo, distance errors, and the same dynamical cuts we apply to the data. The 0.5 and 1~Gyr models are clearly inconsistent with the data, whereas at the noise level of the data the 4~Gyr and phase-mixed models are nearly indistinguishable.

We quantify any preference for a dynamical age of the debris (i.e., time since stripping) in Fig.~\ref{fig: timing}. We scan through $t \in [0.5,13]~\rm{Gyr}$ and compare the log-likelihood of the best fit model at each age to the fully phase-mixed model, $\ln \mathcal{L}\left(t\right) - \ln \mathcal{L}_{\rm mixed}$. We estimate noise in this quantity from the scatter between independent draws of model particles at each $t$ (e.g., orbits and distance errors). The spread is drawn around $\ln \mathcal{L}\left(t\right) - \ln \mathcal{L}_{\rm mixed} = 0$ at the 68 and 95\% level. A recent deposition is strongly excluded, with $\Delta\ln\mathcal{L}= -2695$ and $-427$ at $t=0.5$ and 1~Gyr. At these times the arcs are displaced from $v_r=0$, and have not had enough time to phase-mix to blur individual shell at different energies. Beyond $4~\rm{Gyr}$, the curve stays close to zero, comparable to the noise between independent realizations. We therefore conclude that both shells were deposited more than $\sim$3~Gyr ago in the scenario that each shell was released at a single pericenter.

\subsection{Density Breaks from the Spatial Distribution of Giants}\label{sec: density_breaks}

In addition to the kinematic signature of shells in the $r-v_r$ space presented in the preceding subsection, the apocenter pileup of merger debris should imprint features in the spatial density of outer halo stars. In particular, the stellar halo's density profile is predicted to have breaks at the radii of these apocenters \citep{Deason2018, Naidu2021}. \cite{Han2022} measure the density profile of GSE debris in the H3 Survey, finding it to be triaxial with two distinct breaks at $r_q \approx 12$~kpc and $r_q \approx 28$~kpc, or $r \approx 10$~kpc and $r \approx 24$~kpc when averaged spherically.

Due to the all-sky, simple selection function of \textit{Gaia} data, we can straightforwardly calculate the approximate spherical density profile of our outer halo giant sample.
First, we select giants with $M_\mathrm{G} < -2.1$ and $G < 16$, which produces a volume-complete sample of giants out to $d_\mathrm{lim} < 40$~kpc. 
Two additional corrections are required, which we apply as weights to the observed stars. 
First, the fraction of stars at a given $G$ that have reported RVS radial velocities falls to $\approx 75\%$ at $G \approx 16$; we fit an empirical fraction $f_\mathrm{RVS}(G)$ using the \textit{Gaia} DR4 catalog and correspondingly weight stars by $w_i = 1/f_\mathrm{RVS}$. 
Second, the effective volume of our survey is reduced by several cuts: off-plane $|b| > 10^\circ$, low-reddening $E(B-V) < 0.3$, masked Magellanic Clouds, and small variations in the effective $d_\mathrm{lim}$ due to extinction. 
We correspondingly evaluate the $V_\mathrm{eff}(r)$ survey volume numerically on a fine grid of radii from $r = 8$~kpc to $r = 32$~kpc.

\begin{figure}
    \centering
    \includegraphics[width=.8\linewidth]{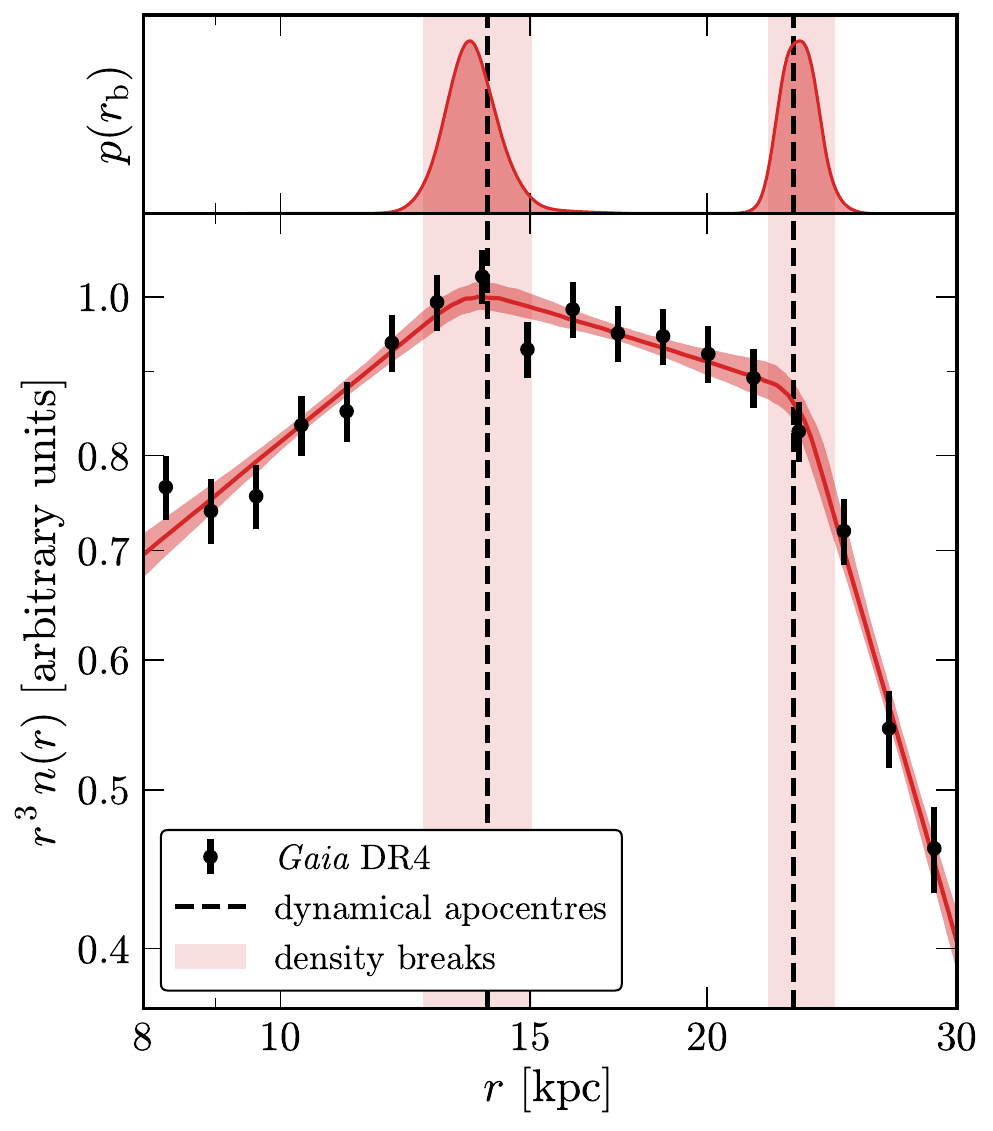}
    \caption{Radial density profile of the completeness-corrected sample of giants. 
    Points with Poisson error bars show the stellar density in radial shells, accounting for the selection function of the dataset.
    The red line shows the best-fit double-power law fit to the (un-binned) dataset, with the posterior distribution of the break radii shown in the top panel.
    The dynamically-derived apocenter radii are indicated for comparison.}
    \label{fig:nr}
\end{figure}
Figure~\ref{fig:nr} shows the binned density of our complete giant sample as a function of Galactocentric radius. 
The density is simply the normalized sum of the selection weights in each radial shell divided by the effective volume of that shell. 
A double-broken density profile is immediately visible.
To quantify this, we fit the dataset as an inhomogenous Poisson point process following the methodology of \cite{Han2022}, adopting the likelihood from \cite{Bovy2012}.
For simplicity we stick to spherical profiles for consistency with our dynamical analysis in Section~\ref{sec: model}, and reserve a full triaxial density model of this dataset for future work. 
Our double power-law model has three slope parameters with two freely varying break radii between them, and the model is fit using the \texttt{emcee} MCMC sampler. 
We confidently measure break radii of $r \approx 14$~kpc and $r \approx 23$~kpc. This is in excellent agreement with the dynamical forward model, which places the shell features at $13$ and $23~\rm{kpc}$ using only the shape of the $v_r$ distribution at each $r$ and no radial density information.

\section{Discussion}\label{sec: discussion}

\subsection{The Outer Shell as a Density Break}

Our fiducial model describes the outer shell as a Gaussian excess of apocenters on top of a single power law. An apocenter distribution with a break is also a good description for the outer shell. This is because the two distributions are both capable of placing an excess of apocenters just inside 25~kpc, and a deficit just outside. This relative difference in the number of apocenters
around 25 kpc is precisely what produces a shell (i.e., a pileup of stars at a particular radius). We therefore interpret the outer shell as the kinematic
signature of the apocenter pileup responsible for the break in the stellar halo density \citep{Deason2013, Deason2018, Han2022}. For the inner shell, a broken power law is not sufficient. This is because a broken power law has a single turnover, which
the data place at $\approx 25~\rm{kpc}$ where the apocenter distribution declines sharply, so it cannot also produce the local maximum at 13~kpc required by the inner shell. 

Additionally, the turnover around 25~\rm{kpc} is not an artifact of incompleteness at large radii. Because the model is fit
to $p(v_r\,|\,r)$ (\S\ref{sec: model}), the number of stars at each radius does not enter, and
refitting our model with only the stars at $r<16~\rm{kpc}$ places the outer shell at
$23.2~\rm{kpc}$ and the inner shell at $13.4~\rm{kpc}$, consistent with the full sample.
This is because there is an excess of fast moving stars at small radii, which must have an apocenter at larger radii. In the data, this is clearly illustrated by the ``shoulders" in Fig.~\ref{fig: v_r_slice}. We provide the restricted $r$ fit in Appendix~\ref{app: restricted_r}.

\subsection{Dynamical Interpretation of the GSE debris}
A massive satellite on a radial orbit sinks by dynamical friction, and loses most of its stars in bursts at pericenters. Each burst deposits debris around the orbital energy of the progenitor at that time, and hence at a smaller apocenter than the last \citep{Naidu2021}. The outer shell, which is broad and contains around $4\times$ as many stars as the inner one, would then correspond to an earlier stripping episode compared to the inner one. 

The separation of the two shells in apocenter can be mapped to energy. If this energy difference reflects orbital decay by dynamical friction between stripping episodes, it gives a rough estimate of the progenitor's mass around the time the shells were deposited. For a nearly radial orbit the energy is set by its apocenter, $E \approx \Phi\left(r_{\rm apo}\right)$. In a logarithmic potential, $\Phi=v_c^2\ln r$, the shells differ by $\Delta E\approx v_c^2\ln(22.8/13.3)\approx0.54 v_c^2 \approx2.4\times10^4~{\rm km^2 s^{-2}}$ for $v_c\approx210~{\rm kms^{-1}}$ (the average circular velocity of our adopted potential at 13–23 kpc).  

If this difference in orbital energy is due to dynamical friction between the release of the two populations, then we can obtain an estimate of the decay rate of a satellite of mass $m$ assuming it is on a circular orbit in a singular isothermal sphere \citep{2008gady.book.....B},
\begin{equation}
r\frac{{\rm d}r}{{\rm d}t}=-0.428\,\ln\Lambda\,\frac{Gm}{v_c},
\label{eq:bt}
\end{equation}
where $\ln\Lambda$ is the Coulomb logarithm. We note that the GSE progenitor was on a nearly radial orbit, so we use Eq.~\ref{eq:bt} only as an order of magnitude estimate of energy loss per orbit. Dividing by $r^2$ gives the fractional decay rate,
\begin{equation}
\frac{{\rm d}\ln r}{{\rm d}t}=-0.428\,\ln\Lambda\,\frac{Gm}{v_c\,r^2},
\end{equation}
and over one orbital period, $T=2\pi r/v_c$, the orbit shrinks by
\begin{equation}
\Delta\ln r\approx 0.428\times2\pi\,\ln\Lambda \frac{Gm}{v_c^2\,r}
\approx 2.7 \ln\Lambda\,\frac{m}{M_{\rm MW}(<r)},
\label{eq:df}
\end{equation}
where we have used $M_{\rm MW}(<r)=v_c^2r/G$.
In the logarithmic potential $\Delta E=v_c^2\,\Delta\ln r$, so the energy lost per orbit is
$\Delta E \approx 2.7\,\ln\Lambda\,v_c^2\,m/M_{\rm MW}(<r)$, and the mass needed to produce the observed separation is
\begin{equation}
m\approx \frac{\Delta E}{v_c^2} \frac{M_{\rm MW}(<r)}{2.7 \ln\Lambda}
=\frac{\ln(22.8/13.3)}{2.7 \ln\Lambda} M_{\rm MW}(<r).
\end{equation}
At $r\approx18$~kpc, between the two apocenters, $M_{\rm MW}( <r) \approx 1.8 \times10^{11}~M_\odot$ in our potential model. We take $\ln \Lambda \approx 1-3$. These assumptions give us a satellite bound mass of 
$m \approx (1-4) \times10^{10}~M_\odot$ at the time the shells were stripped, and hence a lower limit to the mass of the satellite at infall. This is consistent with total masses of order $10^{11}~M_\odot$ inferred for the GSE progenitor
\citep{Naidu2021}.

\begin{figure*}
\centering
\includegraphics[width=0.95\textwidth]{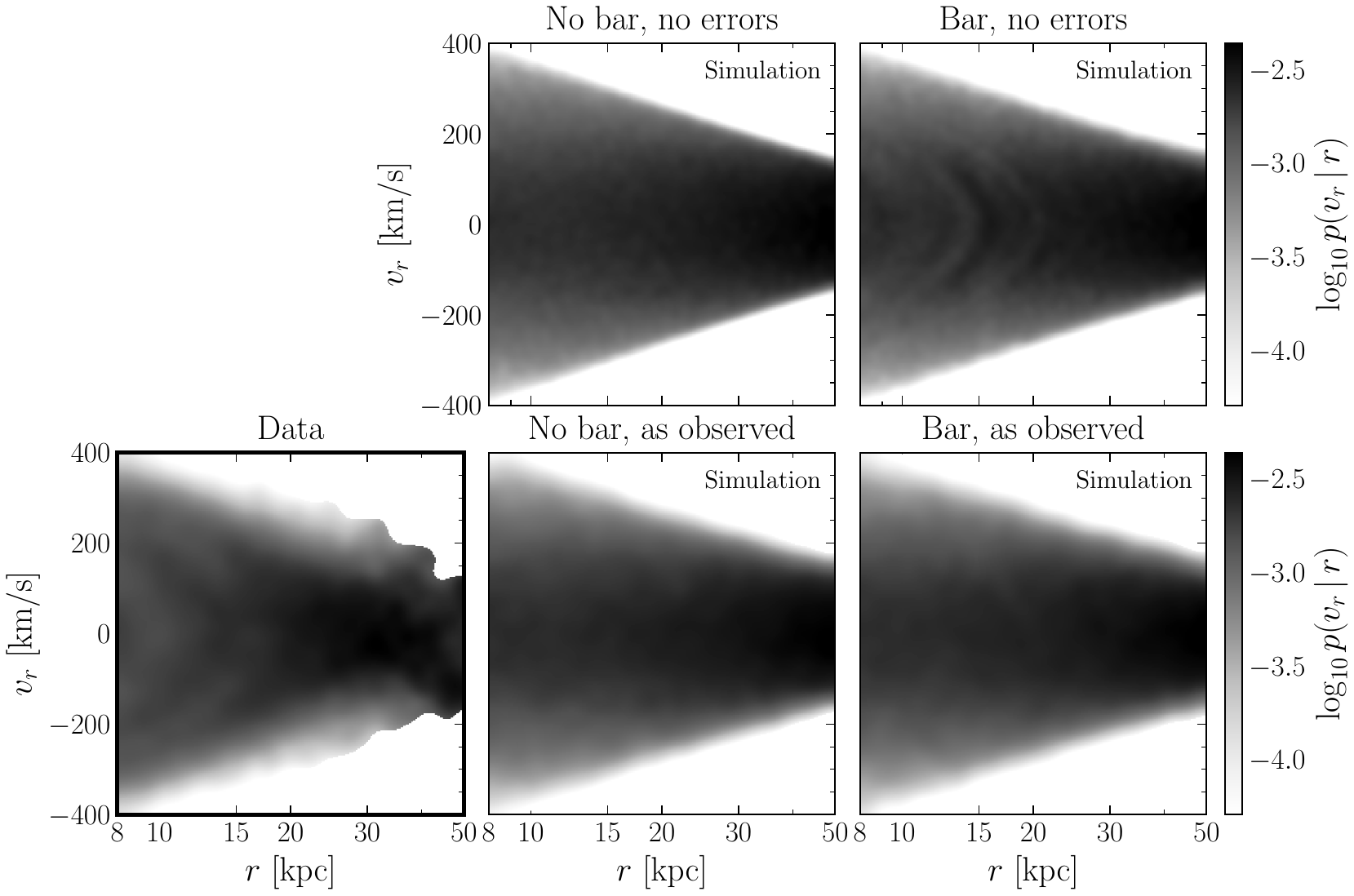}
\caption{Can a decelerating bar produce the shells? All panels show the column normalized density, $\log_{10}p(v_r|r)$. We use narrower kernels here than in Fig.~\ref{fig: data_smooth_diff} to resolve the thin bar induced structure. \textbf{Top row:} two simulations of $10^6$ test particles drawn from our best-fit smooth halo and evolved for 7.7~Gyr, without a bar (left) and with a decelerating bar (right). Every particle between 8 and 50~kpc is shown at its true position and velocity, with no errors or cuts. The bar produces shell-like structures that turn around near 16~kpc. \textbf{Bottom row:} the data (left, thick frame) and the same two simulations observed like the data, with distance errors and our sample cuts, and randomly thinned to the data's total number of stars. After realistic distance errors are added the bar run is indistinguishable from the run without a bar, and neither shows the shells.}
\label{fig: bar}
\end{figure*}

Our dynamical model also fits the intrinsic width of the debris in $\ln r_{\rm apo}$. The outer shell has $\sigma = 0.27 \pm 0.01$ in $\ln{r_{\rm apo}}$, while the inner shell has $\sigma = 0.12 \pm 0.01$ in $\ln{r_{\rm apo}}$ (errors from bootstrapping the data and performing many fits). In a logarithmic potential the energy of a radial orbit is $E = \Phi\left(r_{\rm apo}\right) = v_c^2 \ln{r_{\rm apo}}$, so a Gaussian spread of $\sigma$ in $\ln{r_{\rm apo}}$ translates to an energy spread of 
\begin{equation}\label{eq: sigma_E}
    \sigma_E = v_c^2 \sigma.
\end{equation} Using $v_c\approx210$~\kms, we find energy dispersions of $\sim 1.2\times10^{4}~\rm{km^2 s^{-2}}$ for the outer shell, and $\sim 5.3 \times 10^{3}~\rm{km^2 s^{-2}}$ for the inner shell. 

These energy spreads can be converted into internal velocity dispersions of the material of each shell just prior to stripping. A star leaving the progenitor near pericenter, where the progenitor moves with velocity $\mathbf{v}_p$, has velocity $\mathbf{v}_p + \delta \mathbf{v}$, and orbital energy
\begin{equation}
    E = \Phi(r_{\rm peri}) + \frac{1}{2}\vert \mathbf{v}_p + \delta \mathbf{v}\vert^2 \approx E_{\rm sat} + v_p \delta v_{||},
\end{equation}
where we have assumed $\delta v \ll v_p$.
If $\delta v_{||}$ has dispersion $\sigma_*$, the energy spread in debris is 
\begin{equation}\label{eq: sigma_e_vp}
    \sigma_E \approx v_p \sigma_*.
\end{equation} 
In the logarithmic potential, energy conservation between apocenter and pericenter gives $v_p = v_c \sqrt{2\ln\left( r_{\rm apo} / r_{\rm peri}\right)}$. Combining this with Eq.~\ref{eq: sigma_E} and Eq.~\ref{eq: sigma_e_vp} gives us
\begin{equation}
    \sigma_* \approx \frac{v_c \sigma}{\sqrt{2 \ln \left( r_{\rm apo} / r_{\rm peri}\right)}}.
\end{equation}
For $r_{\rm peri} \approx 1~\rm{kpc}$, this gives $\sigma_* \sim 22$ and $11~\rm{km s^{-1}}$ for the outer and inner shells, respectively. Evaluating the same quantity directly in our adopted potential, as the spread in speed among stars released from a single point at $r_{\rm peri}=1$--$3~\rm{kpc}$ with the fitted distribution of apocenters, gives $\sigma_*=23$--$25$ and $11$--$13~\kms$ for the outer and inner shells, respectively. These estimates make a number of simplifying assumptions, but they suggest that the inner shell of the GSE was stripped from material about half as hot as the material of the outer shell. These values are comparable to the stellar velocity dispersions of the LMC
($\sigma_* \approx 20~\kms$; \citealt{2002AJ....124.2639V}) for the outer shell and of the Sagittarius dwarf galaxy ($\approx10$~\kms; \citealt{2013ApJ...777L..13M}) for the inner one. This supports the interpretation that the GSE progenitor was a massive satellite whose inner shell formed from colder material, released either from its more tightly bound interior or after it had already
been substantially stripped.

\subsection{Effect of Bar Resonances}
\citet{Dillamore2023,Dillamore2024} showed that halo stars trapped at resonances of a rotating bar can form ridges in $(r,v_r)$ that resembles the morphology of the shells that we have found here. They concluded that the inner ``chevrons" identified in \textit{Gaia} DR3 \citep{Belokurov2023} are consistent with bar resonances. Here we explore whether the shells at $13$ and $23~\rm{kpc}$ could be the result of bar resonances.

To test this, we follow \citet{Dillamore2024} and run a test-particle simulation of a decelerating bar in a smooth initial halo with no shells or substructure. We use the barred Milky Way potential of \citet{2022MNRAS.514L...1S} implemented in the \texttt{AGAMA} dynamics package \citep{Vasiliev2019}. The bar is grown over the first $2~\rm{Gyr}$ with a pattern speed of $\Omega_b = 80~\rm{kms^{-1} kpc^{-1}}$, and then decelerates smoothly to $35~\rm{kms^{-1} kpc^{-1}}$ at $7.7~\rm{Gyr}$ (the final snapshot), with a constant dimensionless deceleration rate $\eta=-\dot\Omega_b/\Omega_b^2=0.003$. As the bar slows we lengthen it in inverse proportion to $\Omega_b(t)$, keeping its amplitude fixed, so that it matches the \citet{2022MNRAS.514L...1S} model when $\Omega_b=39~\rm{km s^{-1} kpc^{-1}}$. We follow \citet{Dillamore2024} for the growth, deceleration, and lengthening of the bar, and refer the reader to that work for details.

We draw $10^6$ particles from our best-fit smooth halo (the $K=0$ model of Fig.~\ref{fig: model}, with apocenters between 6 and 100~kpc). The particles are initialized with uniform orbital phases in the spherical average of the axisymmetric potential. Since the potential is flattened, they are close to but not exactly in equilibrium. For comparison, we evolve the same particles without the bar and find no coherent shell-like features.
 
Fig.~\ref{fig: bar} shows the result of this experiment in the column normalized density $p(v_r|r)$. The data is shown in the bottom left (bolded frame) for reference. In the top row, first panel, the simulation without a bar using the full particle sample and no errors is shown. The column normalized density is smooth and featureless. The top right panel shows the effect of the bar, described by \citet{Dillamore2023, Dillamore2024}. The clearest overdensity is a chevron that turns around at $v_r \approx 0$ at 16~\rm{kpc}. There are even fainter chevron features interior and exterior to this arc.

We then mock observe the simulation, by adding distance errors from the catalog near each star's distance, cutting $\vert b \vert < 10~\rm{deg}$, and applying our full sample cuts. We thin the particle number down to the data's total number of stars. Both the no bar and barred cases, with the data's count and errors, do not show any coherent shell-like structures. Over 1000 random thinnings of the simulated data with errors, we find that the 95th percentile of unsharp masked maps gives a median log density difference of 0.02~dex and a 95th percentile of 0.03~dex for both runs, with no thinning exceeding 0.04~dex. In the data, the inner shell rises by 0.08~dex from its interior to its turnaround at 14~kpc. The outer shell rises by 0.09~dex from the minimum between the two shells to its peak. Thus, on amplitude alone, a bar is unlikely to explain the shells seen in the data.

Metallicity provides an alternative test of the origin of the shells. A resonance traps stars based on their orbits alone, so among stars
on similar orbits a bar induced feature should be equally prominent at every metallicity. We find the improvement in log-likelihood per 1000 stars (Fig.~\ref{fig: fe_h}, bottom) is $\approx50$--$70$ for the outer shell and $\approx8$--$13$ for the inner shell at GSE-like metallicities, falls to $\approx6$--$27$ and $\approx3$--$5$ for $\feh<-1.7$, and is zero for $\feh>-0.7$, where in-situ stars dominate. This peaked behavior is expected for debris from a single progenitor.

We conclude that the outer shell at 23~kpc, which lies well beyond the strongest shell-like feature in our barred simulation, is unlikely to be a bar resonance. The inner shell at 13~kpc is close to where the chevrons of the bar form, but its amplitude after distance errors and its dependence on metallicity both favor accreted debris. We have explored order of magnitude variations to the bar's amplitude and find that the fiducial model we present here maximizes the presence of shell-like overdensities. We defer a wider grid of bar models to future work.

\section{Summary and Conclusion}\label{sec: summary}
Using $84,101$ giants on near-radial orbits with spectro-photometric metallicities, distances, and radial velocities from \textit{Gaia} DR4, we have mapped the $(r,v_r)$ plane of the stellar halo between 8 and 50~\rm{kpc}. We identified two nested shell-like structures that are dynamically and chemically consistent with phase-mixed debris of the GSE merger. Our main results are highlighted below:
\begin{itemize}
    \item The conditional velocity distribution contains two symmetric shells that wrap around $13$ and $23~\rm{kpc}$ when accounting for distance uncertainties. 

    \item A forward model with a smooth distribution of apocenters in a spherical halo with {\it Gaia}-like distance errors cannot reproduce the shells. Two additional components containing 42\% and 10\% of the modeled stars improve the fit to data by $\Delta \ln{\mathcal{L}} = 5086$ and reproduce the observed column normalized density $p(v_r|r)$.

    \item The significance (per star) of both shells peaks at $\feh \approx -1.2$, consistent with the mean metallicity of the GSE, and declines towards lower metallicity. There are no detected shell-like structures at $\feh > -0.7$.

    \item The shells are consistent with fully phase-mixed debris, preferring stripping times $\gtrsim 3~\rm{Gyr}$ ago. With the current distance errors we cannot distinguish a $3~\rm{Gyr}$ old model from fully phase-mixed debris. 

    \item A decelerating bar acting on a smooth halo produces chevrons near 16~kpc, but after distance errors and our sample cuts the bar run is indistinguishable from a simulation without a bar. Together with the metallicity dependence of the shells, this favors accreted debris over bar resonances.

    \item If the nested shells arise from the decay of the GSE under dynamical friction, we estimate a bound satellite mass of $1-4 \times 10^{10}~M_\odot$ at stripping time. From the widths of the shells, we estimate that the inner shell  had an internal velocity dispersion of $\sigma_* \approx 12~\rm{\kms}$ while the outer shell was twice as hot with $\sigma_* \approx 24~\rm{\kms}$. 
\end{itemize}

The identification of shells in the Milky Way presents an exciting opportunity to constrain the progenitor properties of the GSE merger. Furthermore, the shells span a large radial extent from $8$ to $30~\rm{kpc}$, providing an excellent probe of the dark matter halo over a vast radial range. Membership modeling of shell debris, or full forward models of the shells with a background component as we explore here, can therefore be used to place new constraints on the distribution of dark matter in the Galaxy. 

Deeper spectroscopic samples are needed to characterize even more distant echoes of GSE beyond $50~\rm{kpc}$, where the earliest stripped debris are expected to reside. A full accounting of the GSE shells will provide detailed constraints on the GSE merger, including progenitor properties and dynamics. Furthermore, it will provide a rich dataset to construct and test detailed dynamical models of the Galaxy.  

\begin{figure*}
\centering
\includegraphics[width=0.9\textwidth]{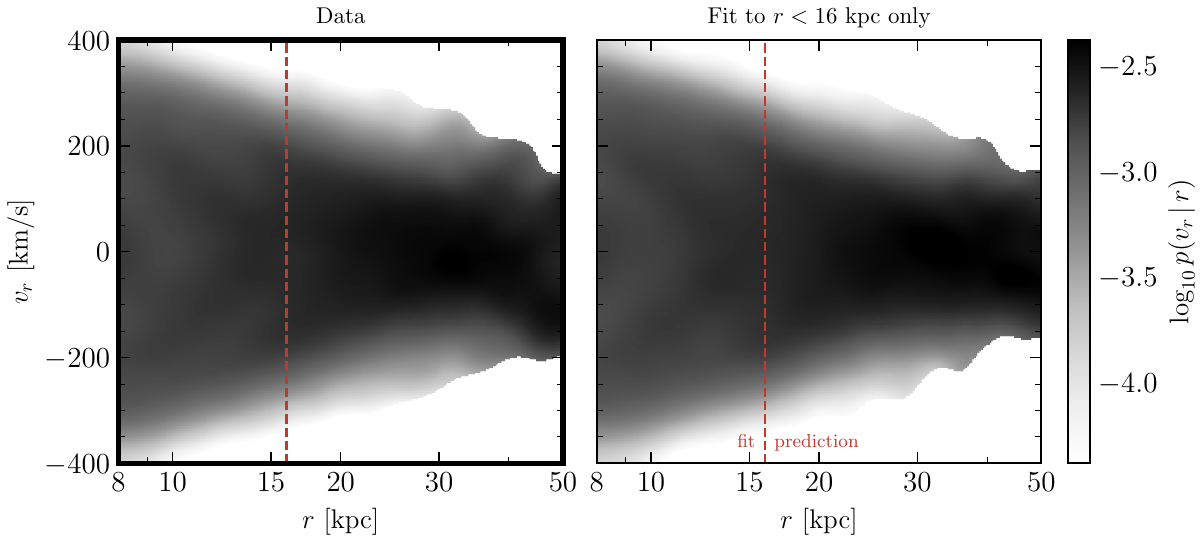}
\caption{The outer shell is recovered from stars that lie well inside it. \textbf{Left:} the column normalized density of the data, as in the middle column of Fig.~\ref{fig: data_smooth_diff}. \textbf{Right:} a realization of our two-shell model fit only to the stars at $r<16~\rm{kpc}$ (left of the dashed line). To the right of the dashed line the model is a prediction.}
\label{fig: restricted_fit}
\end{figure*}

\section*{Acknowledgements} Support for JN was provided by Harvard University through the Institute for Theory and Computation Fellowship and by the National Science Foundation under Cooperative Agreement PHY-2525568 (The NSF AI Institute for Artificial Intelligence and Fundamental Interactions).
Support for this work was provided by NASA through the NASA Hubble Fellowship grant HST-HF2-51600.001-A awarded by the Space Telescope Science Institute, which is operated by the Association of Universities for Research in Astronomy, Incorporated, under NASA contract NAS5-26555.

This work has made use of data from the European Space Agency (ESA) mission {\it Gaia} (\url{https://www.cosmos.esa.int/gaia}), processed by the {\it Gaia} Data Processing and Analysis Consortium (DPAC, \url{https://www.cosmos.esa.int/web/gaia/dpac/consortium}). Funding for the DPAC has been provided by national institutions, in particular the institutions
participating in the {\it Gaia} Multilateral Agreement.
This research has made extensive use of NASA's Astrophysics Data System Bibliographic Services.

We used the large language model Claude (Anthropic) to help with
code development and text editing, and we take full responsibility
for the content of this paper. 

\facilities{Gaia}

\begin{appendix}

\section{Restricting the Fit to within 16~kpc}\label{app: restricted_r}

 Here we explore the robustness of our constraints to the distance selection and selection function effects at large distances. Our dynamical forward model is only compared through its conditional distribution $p(v_r|r)$, so the number of stars observed at each radius does not enter into our fits. Additionally, a shell is constrained not only by the stars near its apocenter, but by all stars interior to it traveling outbound or inbound from its apocenter. Thus, in the presence of an outer halo shell, one expects an enhancement of fast moving stars at small distances. This is indeed what we see in Fig.~\ref{fig: v_r_slice}.

 As a direct test, we refit the fiducial two-shell model of \S\ref{sec: model} using only stars at $r<16~\rm{kpc}$, well inside the outer shell's turnaround and where the sample is most complete. The best-fit apocenters are $13.4$ and $23.2~\rm{kpc}$, with widths $\sigma=0.13$ and $0.27$ and mixture weights $0.11$ and $0.44$. These are in agreement with the fit to the full sample.

 Fig.~\ref{fig: restricted_fit} compares the restricted fit to the data at all radii. The model reproduces the data out to $\approx30~\rm{kpc}$, including the turnaround of the outer shell, which lies beyond every star used in the fit. This demonstrates that the outer shell is not a product of incompleteness at large radii.

\end{appendix}

\clearpage
\bibliography{thebib}{}
\bibliographystyle{aasjournalv7}

\end{document}